\documentclass[11pt,a4paper]{article}
\usepackage[margin=25mm,top=24mm,bottom=24mm]{geometry}
\usepackage[T1]{fontenc}
\usepackage{lmodern,amsmath,amssymb,amsthm,graphicx,booktabs}
\usepackage{titlesec}
\DeclareMathSizes{10}{10}{8}{6}
\usepackage[hidelinks,pdfauthor={A. M. Silva},pdftitle={Quantum Resource Geometry and Regge Curvature}]{hyperref}
\titlespacing*{\section}{0pt}{2.3ex plus .6ex}{1.1ex}
\titlespacing*{\subsection}{0pt}{1.9ex plus .3ex}{.8ex}
\newtheorem{thm}{Theorem}
\newtheorem{prop}{Proposition}
\newtheorem{lem}{Lemma}
\newcommand{\R}{\mathbb R}
\newcommand{\Z}{\mathbb Z}
\newcommand{\E}{\mathbb E}
\newcommand{\cA}{\mathcal A}
\newcommand{\cR}{\mathcal R}
\newcommand{\eps}{\varepsilon}
\newcommand{\conv}{\operatorname{conv}}
\newcommand{\ran}{\operatorname{range}}
\newcommand{\dd}{\mathrm d}
\newcommand{\PW}{P_{\mathrm W}}
\newcommand{\PS}{P_{\mathrm S}}
\newcommand{\Tor}{\mathbb T^3}
\newcommand{\cat}{\mathrm{CAT}(0)}
\newcommand{\half}{\tfrac12}
\begin{document}
\begin{center}
{\LARGE\bfseries Quantum Resource Geometry and Regge Curvature\par}
\vspace{10pt}
{\large A. M. Silva\par}
\vspace{4pt}
{\small Instituto de F\'isica, Universidade de S\~ao Paulo (IFUSP), S\~ao Paulo, SP, Brazil\par}
\end{center}
\begin{abstract}
In a quantum network, the cost of sharing a Bell pair can serve as a measure of distance between two sites. Given a set of such distances, one can ask to what extent the geometry of the network determines the cost of distributing multipartite entanglement. When the sites lie in a Euclidean flat in the asymptotic spectrum of tensors, the cost of sharing a coherent bit among them equals the normalized mean width of their convex hull. For four sites, this width depends on the same dihedral angles that enter the Regge curvature in three dimensions. The alternating sum of these costs over the tetrahedra, faces and edges of a closed triangulated three-manifold then gives the Regge functional divided by $2\pi$. On a flat three-torus with grid spacing $1/N$, however, two spectral points agree on every edge and face but give alternating sums of $0$ and $N^2$. For an infinite lattice in a common spectral space, translation invariance and additivity of distances over two successive steps along each axis suffice to recover the mean-width formula. The same formula arises as the limiting mean storage time of a quantum memory accessed once by each site. For timing signals derived from banks of $n$ independent spins, the error in the alternating sum on the periodic grid is $O(N^2/n)$.
\end{abstract}

\section{Introduction}\label{sec:intro}
Consider a quantum network in which the laboratories have access to a common memory at different times. To prepare a Bell pair the memory has to store a qubit between the two contacts, and the mean storage time gives a measure of distance between the laboratories. If several laboratories are to share a coherent bit in the form of a Greenberger--Horne--Zeilinger state, the qubit must be kept from the first contact to the last. For three laboratories the duration of this interval is half the sum of the three pairwise intervals, so that its mean can be calculated from the distances alone.

For four laboratories the mean duration depends in general on how the contact times are distributed, even when all six distances are known. If these distances are the edges of a Euclidean tetrahedron, its geometry nevertheless gives a prediction for the cost of sharing the bit. By a theorem of OpenAI and community contributors~\cite{openai}, the price of a bit shared by sites in a Euclidean flat of the asymptotic spectrum of tensors is the normalized mean width of their convex hull. For a regular tetrahedron of unit side this gives
\begin{equation}\label{eq:intro}
 3\left(1-\frac{\arccos(1/3)}{\pi}\right)=1.824520\ldots .
\end{equation}

Here \(\arccos(1/3)\) is the interior dihedral angle. The dependence on this angle provides a way of comparing the geometric prediction with preparation costs throughout a network. When the tetrahedra form a triangulated three-manifold, the sum of the angles around an edge can differ from \(2\pi\) by an amount known as the deficit angle in Regge calculus~\cite{regge}. In the sum of the widths each of these angles occurs with a coefficient proportional to the length of the edge. Subtracting the contributions of the triangular faces and adding the edge lengths leaves precisely the sum of the lengths times their deficits divided by \(2\pi\). A measurement of the multipartite costs can therefore be compared with the curvature calculated from the edge lengths alone.

The relation to Regge curvature and the example of a communication star supplying a single tetrahedron appeared in~\cite{qrt}. On a triangulation each laboratory belongs to several tetrahedra, and the prices assigned in one cell can restrict those in the others. Section~\ref{sec:torus} gives two spectral points on the entire periodic grid that agree on every edge and face, although their alternating sums differ by \(N^2\) on a torus of unit side. Their direct pair prices differ across a body diagonal, which is absent from the triangulation. Section~\ref{sec:rigid} gives conditions under which an extension of the distance data to an infinite lattice determines all the prices.

Section~\ref{sec:memory} realizes both assignments on every subset of the grid by varying the distribution of contact times while keeping the memory protocol fixed. At any instant between contacts, a surface separates the sites that have already used the memory from those still waiting. Its Euler characteristic determines the contribution of that interval to the alternating sum. Section~\ref{sec:resolution} then compares two schedules on five sites for which even the complete pair data agree. For a sequence of finer grids the same model permits a separate calculation of the error due to the finite number of spins used to set the times. At \(n=N^2\) spins per bank this error has a nonzero limit although the Regge functional of the measured lengths tends to zero.

\section{Spectral prices and the Regge functional}\label{sec:setup}
\subsection{The price of a shared bit}
Let \(U\) be a finite set of sites, each associated with one factor of a complex tensor. A spectral point \(F_U\) in the sense of Strassen~\cite{strassen} takes nonnegative values, maps zero to zero and the unit product tensor to one, and is monotone under local linear maps. It satisfies
\[
 F_U(X\oplus Y)=F_U(X)+F_U(Y),\qquad
 F_U(X\otimes Y)=F_U(X)F_U(Y).
\]
The direct sum uses separate blocks at every site and the product groups the factors at the same site. For \(\varnothing\ne S\subseteq U\), the diagonal tensor \(D_S(q)\) carries a common label with \(q\) values. Omitting trivial factors outside \(S\), the tensor and the price \(P(S)\) of a shared bit are
\begin{equation}\label{eq:price}
 D_S(q)=\sum_{j=1}^q\bigotimes_{i\in S}|j\rangle_i,\qquad
 P(S)=c_U\log_2 F_U(D_S(2)),\qquad c_U>0 .
\end{equation}
A singleton has price zero, while \(P(U)=c_U\) for \(|U|\ge2\) by direct-sum additivity. More generally the price of \(D_S(q)\) is \(P(S)\log_2 q\). Indeed, \(F_U(D_S(q))\) is multiplicative and nondecreasing in \(q\), so the result follows by bounding \(q^m\) between consecutive powers of two and taking \(m\)th roots.

In a spectral space~\cite{openai}, adjoining trivial factors preserves the scaled logarithmic value of every nonzero tensor. The restriction rule of~\cite{openai} gives such a compatible family from a single spectral point on \(U\), with calibration \(P(S)\) on each subset of positive diameter. The pair prices define the distances \(d(i,j)=P(\{i,j\})\). Bryant and Tupper~\cite{diversity} describe the full set function \(P\) in terms of spectral diversities.

Interpreting the spectral price~\eqref{eq:price} as a preparation cost requires a choice of resources and operations. Section~\ref{sec:memory} derives such a cost directly for a quantum memory.

\subsection{The alternating sum}
Let \(K\) be a finite triangulation of a closed three-manifold with edge lengths \(l_{ij}=d(i,j)\). On each tetrahedron assume the Gram matrix \(((l_{0i}^2+l_{0j}^2-l_{ij}^2)/2)_{i,j=1}^3\) is positive definite. The lengths determine the tetrahedron up to Euclidean isometry, and adjacent tetrahedra induce the same metric on their common face. The Regge functional of this piecewise Euclidean metric is
\begin{equation}\label{eq:regge}
 \cR_K(l)=\sum_e l_e\eps_e,\qquad
 \eps_e=2\pi-\sum_{T\supset e}\theta_{eT},
\end{equation}
where \(\theta_{eT}\) is the interior dihedral angle of \(T\) at \(e\). With this normalization, \(\cR_K\) converges to one half of the integral of the scalar curvature under the hypotheses of Cheeger, M\"uller and Schrader~\cite{cms}.

The quantity to compare with \(\cR_K/(2\pi)\) is the alternating sum
\begin{equation}\label{eq:alt}
 \cA_K(P)=\sum_T P(T)-\sum_f P(f)+\sum_e P(e),
\end{equation}
over tetrahedra \(T\), faces \(f\) and edges \(e\), each counted once. The first intrinsic volume \(V_1\) is the mean width normalized to give a segment its length. In terms of a standard Gaussian vector \(g\) in the ambient Euclidean space~\cite{sudakov},
\begin{equation}\label{eq:width}
 V_1(\conv\{x_i:i\in S\})=
 \sqrt{\frac{\pi}{2}}\,\E\left(\max_{i\in S}g\cdot x_i-\min_{i\in S}g\cdot x_i\right).
\end{equation}
The range of three numbers is half the sum of their pairwise distances, so \(V_1(f)\) is half the perimeter. For a tetrahedron,
\begin{equation}\label{eq:tet}
 2\pi V_1(T)=\sum_{e\subset T}l_e(\pi-\theta_{eT}).
\end{equation}
In the Steiner formula for the volume of the parallel body at distance \(r\), the coefficient of \(r^2\) is \(\pi V_1(T)\). The contribution along each edge is its length times the area of a sector of radius \(r\) and angle \(\pi-\theta_{eT}\), giving~\eqref{eq:tet}.

An interior edge is incident on as many tetrahedra as faces, since its link is a circle. In \(2\pi\cA_K\) the terms \(\pi l_e\) in~\eqref{eq:tet} cancel the contributions from the face perimeters, leaving the deficit angle as the coefficient of \(l_e\). For arbitrary prices put \(\Delta_\sigma=P(\sigma)-V_1(\sigma)\). Then
\begin{equation}\label{eq:balance}
 \boxed{\displaystyle
 \cA_K(P)-\frac{\cR_K(l)}{2\pi}
       =\sum_T\Delta_T-\sum_f\Delta_f .}
\end{equation}
For a boundary edge the link is an interval, giving \(\pi-\sum_{T\supset e}\theta_{eT}\) in place of the interior deficit. The use of \(V_1\) is specific to three dimensions, where the hinges are edges.

\section{Two spectral points on the same flat torus}\label{sec:torus}
Each laboratory belongs to several tetrahedra. It is therefore natural to ask whether the ambiguity in~\eqref{eq:balance} persists when a single spectral point determines the prices on the entire vertex set.

\begin{figure}[htb]
\centering
\includegraphics[width=.93\linewidth]{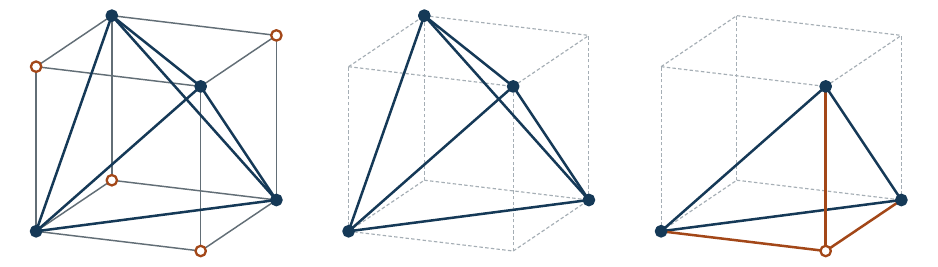}
\caption{Each grid cube (left) contains a regular tetrahedron (centre) and four corner tetrahedra, one of which is shown on the right. Filled circles mark the even vertices. The cube edges have length \(a\) and the face diagonals have length \(\sqrt2a\).}
\label{fig:cell}
\end{figure}

Subdivide the flat torus \(\Tor=\R^3/\Z^3\) into cubes of side \(a=1/N\) with \(N\ge4\) even. The parity of the sum of the integer grid coordinates is then well defined. The four even vertices of each cube form a regular tetrahedron. Each odd vertex forms a corner tetrahedron with its three nearest even neighbours (Figure~\ref{fig:cell}). Adjacent cubes use the same diagonal on their common face. Write \(K_N\) for this triangulation.

\begin{thm}[Identical edge and face prices]\label{th:torus}
For every even \(N\ge4\) there are two calibrated spectral points on all \(N^3\) vertices of \(K_N\) that assign to each edge its length and to each face half its perimeter. Their alternating sums satisfy
\begin{equation}\label{eq:extremes}
 \cA_{K_N}(\PW)=0,\qquad \cA_{K_N}(\PS)=N^2 .
\end{equation}
\end{thm}
\begin{proof}
Represent each coordinate cycle by a regular \(N\)-gon of side \(a\), placing the three polygons in mutually orthogonal planes. With
\[
 u_j=\frac{a}{2\sin(\pi/N)}
 \left(\cos\frac{2\pi j}{N},\sin\frac{2\pi j}{N}\right),
 \qquad x_{ijk}=(u_i,u_j,u_k)\in\R^6 ,
\]
the vertices of each grid cube form a Euclidean cube of side \(a\), including across the periodic identifications. The Euclidean construction of~\cite[Theorem 1.1]{openai} applied to the full configuration gives \(\PW(S)=V_1(\conv\{x_v:v\in S\})\) for every nonempty subset \(S\). Each tetrahedron retains its original shape. Since the metric is flat, all the deficits vanish and~\eqref{eq:balance} gives the first equality.

For the second spectral point, consider a star with one arm for each vertex and a common hub. Assign to the arm at \(v\) the price
\begin{equation}\label{eq:arms}
 \rho_v=\begin{cases}
 a/\sqrt2 & \text{if \(v\) is even},\\
 a(1-1/\sqrt2) & \text{if \(v\) is odd}.
 \end{cases}
\end{equation}
On the full vertex set \(U\), take the singleton quantum functional of Christandl, Vrana and Zuiddam~\cite{cvz} with weights \(\rho_v/c_U\), where \(c_U=\sum_{v\in U}\rho_v\). Its scaled logarithm is the maximum of the sum of the one-site entropies weighted by \(\rho_v\) over normalized states in the orbit closure. For \(D_S(2)\) with \(|S|\ge2\), the local ranks bound these entropies by one bit on \(S\) and zero elsewhere. The normalized state attains all the bounds simultaneously, giving
\[
 \PS(S)=\sum_{v\in S}\rho_v\quad (|S|\ge2).
\]
An axial edge joins vertices of opposite parity and therefore costs \(a\). A face diagonal joins two even vertices and costs \(\sqrt2a\). On each triangle the three arm prices add up to half the perimeter, as each arm enters the sum of the edge lengths twice.

To sum over the triangulation, collect the terms proportional to \(\rho_v\) in~\eqref{eq:alt}. The tetrahedra, faces and edges incident on \(v\) correspond to the triangles, edges and vertices of its link. The coefficient of \(\rho_v\) is therefore the Euler characteristic of a two-sphere. Since half the vertices have each parity,
\[
 \cA_{K_N}(\PS)=2\sum_{v\in U}\rho_v
 =2\,\frac{N^3}{2}\left(\frac{a}{\sqrt2}+a\left(1-\frac1{\sqrt2}\right)\right)=N^2 .
\]
\end{proof}

The axial edges fix the unit of length in both constructions. The price of a bit shared by all \(N^3\) sites can differ. An enumeration of the periodic simplices for \(N=4,6,8,12\) gave a maximum difference below \(10^{-14}\) between the two sets of edge and face prices in units of the torus side.

\subsection{The price across a body diagonal}\label{sec:fifth}
The two spectral points give the same intrinsic metric on the triangulation, but the price across a body diagonal is \(\sqrt3a\) for the product of polygons and \(a\) for the star. This price constrains the four-party price for any spectral point with the given edge data.

Let \(A,B,C,D\) be the even vertices of a cube and \(X\) the odd vertex opposite \(D\). By submodularity on intersecting sets~\cite[Proposition 5.2]{openai}, applied twice to the three triples \(YDX\) with \(Y=A,B,C\), and monotonicity under discarding the copy at \(X\),
\[
 P(ABCD)\le P(ABCDX)
 \le\sum_{Y=A,B,C}P(YDX)-2d(D,X).
\]
Here the letters in each argument denote a set of sites. Each triple costs at most half its perimeter~\cite[Section 5.1]{openai}. Substituting \(d(Y,D)=\sqrt2a\) and \(d(Y,X)=a\) yields
\begin{equation}\label{eq:probe}
 2P(ABCD)\le 3(\sqrt2+1)a-d(D,X).
\end{equation}
Consequently \(d(D,X)>(3-\sqrt2)a\) excludes the star price \(2\sqrt2a\). Even at \(d(D,X)=\sqrt3a\), the bound of approximately \(2.755a\) still exceeds the mean width of \(2.580a\).

If adjacent cells need only agree on shared labels on their common face, each tetrahedron can use either assignment in Theorem~\ref{th:torus}. Appendix~\ref{app:sparse} examines the resulting errors.

\section{Rigidity of the prices on an infinite lattice}\label{sec:rigid}
An extension of the two constructions to all points of the torus with their intrinsic distances is impossible. In a spectral space the sum of the squared diagonals of a quadrilateral cannot exceed the sum of its squared sides~\cite[Corollary 3.4 and Theorem 4.3]{openai}. For four equally spaced sites on a coordinate circle of unit circumference, the intrinsic distances would require \(2(1/2)^2\le4(1/4)^2\).

On an infinite lattice the sites can instead be extended indefinitely in each coordinate direction. The three generators specify translations without prescribing lengths or angles.

\begin{thm}[Lattice rigidity]\label{th:rigidity}
Suppose the sites of \(\Z^3\) belong to a common spectral space with translation-invariant pair distances \(d\). If the three generators \(e_1,e_2,e_3\) satisfy
\begin{equation}\label{eq:two}
 d(0,2e_i)=2d(0,e_i)\qquad (i=1,2,3),
\end{equation}
there is a positive semidefinite matrix \(G\) such that
\begin{equation}\label{eq:rigid}
 d(x,y)^2=(x-y)^\top G(x-y),\qquad
 P(S)=V_1\bigl(\conv\{G^{1/2}x:x\in S\}\bigr)
\end{equation}
for every pair of sites and every finite nonempty \(S\subset\Z^3\). If \(d(0,x)\ge c|x|\) for some \(c>0\), then \(G\) is positive definite.
\end{thm}
\begin{proof}
The geodesic extension and curvature theorems of~\cite[Corollary 3.4 and Theorem 4.3]{openai} give an embedding of the array into a complete geodesic \(\cat\) spectral space that preserves all prices. For the midpoint \(m\) of a segment with endpoints \(p,r\) and any point \(z\),
\begin{equation}\label{eq:mid}
 2d(z,m)^2\le d(z,p)^2+d(z,r)^2-\half d(p,r)^2 .
\end{equation}
Taking \(p,r\) to be the endpoints of one diagonal and applying~\eqref{eq:mid} at both remaining vertices gives the quadrilateral inequality by the triangle inequality.

Write \(q(x)=d(0,x)^2\). Translation invariance applied to the quadrilateral \(0,x,x+u,u\) gives
\[
 q(x+u)+q(x-u)\le 2q(x)+2q(u).
\]
For \(u=e_i\), equation~\eqref{eq:two} makes \(0\) the midpoint of the segment from \(-u\) to \(u\). Equation~\eqref{eq:mid} with \(z=x\) then gives the reverse inequality. The function
\[
 q(x)-\sum_{i=1}^3 q(e_i)x_i^2
\]
has zero second difference in each coordinate and is therefore affine in each integer variable separately. Its expansion in square-free monomials has no constant term, since \(q(0)=0\). The symmetry \(q(-x)=q(x)\) removes the linear and cubic terms, leaving only the three cross terms. Hence \(q(x)=x^\top Gx\), with
\[
 G_{ii}=q(e_i),\qquad
 2G_{ij}=q(e_i+e_j)-q(e_i)-q(e_j)\quad(i\ne j).
\]
By homogeneity the quadratic form is nonnegative on rational vectors, and continuity extends this conclusion to real vectors. The same argument applied to \(q(x)-c^2|x|^2\) proves positive definiteness under the additional lower bound.

To determine the higher prices, it remains to extend the lattice to a Euclidean flat in the same spectral space. For \(x\in\mathbb Q^3\), choose a positive integer \(m\) such that \(mx\in\Z^3\) and place \(x\) a fraction \(1/m\) along the segment from \(0\) to \(mx\). The quadratic distance formula puts the positive integer multiples of a lattice vector in order on a geodesic. Passing to a common multiple and using uniqueness of geodesics shows that the placement is independent of \(m\).

Write \(\|x\|_G^2=x^\top Gx\). For rational \(x,y\), convexity of the distance between geodesics from the origin to \(mx,my\) gives \(d(x,y)\le\|x-y\|_G\) for a common denominator \(m\). The origin is still the midpoint of the segment from \(-x\) to \(x\), so~\eqref{eq:mid} gives
\[
 d(y,x)^2+d(y,-x)^2\ge 2\|y\|_G^2+2\|x\|_G^2 .
\]
By the parallelogram identity the two squared upper bounds add to the right-hand side. Both distances must therefore attain their bounds. Completing the rational grid and identifying null directions gives an isometric copy of \(G^{1/2}\R^3\). The mean-width theorem on this flat~\cite[Theorem 5.3]{openai} proves the second equality in~\eqref{eq:rigid}.
\end{proof}

The assumption of a common spectral space is essential. Consider a cubic lattice on which each nearest-neighbour link supplies Bell pairs at unit cost. The three equalities in~\eqref{eq:two} hold. Entanglement swapping along two links gives a Bell pair across a unit square at cost two, and each of the two coordinate cuts separating its endpoints requires a distinct link. Both diagonals therefore cost two. The sum of their squares is eight, twice the sum for the sides, in violation of the quadrilateral inequality.

For the curvature identity it suffices that the prices on each tetrahedron admit an extension to a lattice satisfying Theorem~\ref{th:rigidity}. The extensions can differ from one tetrahedron to the next. Provided the prices agree on common faces,~\eqref{eq:balance} gives \(2\pi\cA_K=\cR_K\) even when the assembled metric is curved.

\section{Preparing a shared state with a quantum memory}\label{sec:memory}
A spectral point assigns a value to a tensor without specifying how to prepare the corresponding state. Consider a protocol in which each laboratory interacts with a common quantum memory at a single time \(t_i\). The memory is the only quantum system connecting distinct contact times. The output registers start in a product state and each is isolated after its contact. Laboratories with simultaneous access may act jointly. Classical communication is free and there is no initial entanglement. The schedule is independent of the request and known before preparation. Operations at a contact are instantaneous and preparation must succeed exactly for every schedule.

For a memory of dimension \(D(t)\), the cost in qubit-time is the integral of \(\log_2 D(t)\). An inactive memory has \(D=1\). The cost excludes the generation of the schedule, the operation of the clock and the storage of the final outputs.

\begin{prop}[Minimum storage cost]\label{prop:memory}
For fixed contact times the minimum cost of preparing \(q^{-1/2}D_S(q)\) is
\begin{equation}\label{eq:range}
 C_S(q\mid t)=\left(\max_{i\in S}t_i-\min_{i\in S}t_i\right)\log_2 q .
\end{equation}
\end{prop}
\begin{proof}
Any cut between successive distinct contact times of the requested laboratories separates the outputs into two nonempty sets. The target has Schmidt rank \(q\) across the cut and must be the same pure state in every classical branch of nonzero probability. Since the memory dimension bounds the Schmidt rank across the cut, \(D(t)\ge q\) between the first and last requested contacts.

The bound is attained by sequential preparation~\cite{seq}. The first laboratory prepares a uniform superposition of \(q\) basis states and coherently copies the basis label into the memory. At each intermediate contact a controlled addition modulo \(q\) transfers the label to a fresh register while retaining it in memory. The last laboratory swaps the memory state into its output register. Laboratories with simultaneous access can perform these operations jointly, so no storage time is required if all contacts coincide.
\end{proof}

For a shared bit the expected cost is the mean interval between the first and last contacts. A Bell pair therefore costs \(\E|t_i-t_j|\), and the range identity of Section~\ref{sec:setup} gives half the perimeter for any triple. The cost for four laboratories can depend on the distribution of contact times even when all six pair distances are fixed.

\subsection{Storage costs for the two spectral points}\label{sec:schedules}
Write \(C(S)=\E C_S(2\mid t)\). A realization of a price assignment on \(U\) requires a single distribution of the vector \((t_v)_{v\in U}\) for all requests, including those involving sites in different cells.

\begin{prop}[Two distributions of contact times]\label{prop:schedules}
Under the assumptions of Proposition~\ref{prop:memory}, each of the spectral points in Theorem~\ref{th:torus} admits a distribution of contact times on \(U\) in the same interval \([0,N^2/2]\) such that
\[
 \E C_S(q\mid t)=P(S)\log_2 q
 \qquad(\varnothing\ne S\subseteq U,\ q\ge2).
\]
The expected minimum storage costs for a shared bit therefore give the two sums in~\eqref{eq:extremes}.
\end{prop}
\begin{proof}
Let \(g=R\omega\) be a standard Gaussian vector in \(\R^6\), with \(R=|g|\) independent of its direction \(\omega\). For the vertices \(x_v\) of the product of polygons in Theorem~\ref{th:torus}, draw a single direction \(\omega\) uniformly on the unit sphere and set
\[
 h_v=\sqrt{\pi/2}\,(\E R)\,\omega\cdot x_v,\qquad
 t_v=h_v-\min_{w\in U}h_w .
\]
The shift leaves every interval unchanged. Since the range is homogeneous of degree one, averaging first over \(R\) in~\eqref{eq:width} gives \(C(S)=\PW(S)\). The diameter of the product is \(\sqrt3a/\sin(\pi/N)\le\sqrt3/2\). With \(\E R\le\sqrt6\) this bounds the largest contact time by \(3\sqrt\pi/2<N^2/2\).

For the star, put \(c_U=\sum_{v\in U}\rho_v=N^2/2\) with the weights in~\eqref{eq:arms}. Draw a single site \(J\) with probability \(\rho_J/c_U\) and set
\[
 t_J=c_U,\qquad t_v=0\quad(v\ne J).
\]
For \(|S|\ge2\) the interval has length \(c_U\) precisely when \(J\in S\). Hence \(C(S)=c_U\,\Pr(J\in S)=\sum_{v\in S}\rho_v=\PS(S)\). A singleton requires no storage in either case. The factor \(\log_2 q\) follows from~\eqref{eq:range}.
\end{proof}

The two experiments charge the same amount per unit of storage time. They differ in how often the memory has to remain active and for how long. In the star schedule, for example, a request on an axial edge entails a wait of \(N^2/2\) with probability \(2/N^3\), giving a mean of \(1/N\). The schedule based on a random direction has a bound independent of \(N\). In the star the full interval is necessary since \(\PS(U)=N^2/2\). The equality of prices concerns the mean cost of the shared labels \(D_S(q)\) with free joint operations at simultaneous contacts. It gives no prescription for preparing a general tensor at its spectral price.

\subsection{From pair distances to mean width}
Suppose the contact times depend linearly on a common set of timing signals \(X\), with \(\E|X|<\infty\). The response vector \(b\) of a laboratory specifies its contact time \(t(b)=t_0+b\cdot X\). A common shift \(t_0\) cancels from~\eqref{eq:range}, so the cost of a Bell pair between settings \(b\) and \(b'\) is \(p(b-b')\), where \(p(v)=\E|v\cdot X|\).

\begin{prop}[Euclidean pair distances]\label{prop:timing}
Suppose \(p(b)^2=b^\top Gb\) throughout the linear span of the available settings, for some positive semidefinite matrix \(G\). Then, for any finite collection of settings \(b_i\) in this span,
\begin{equation}\label{eq:zonoid}
 \E\ran_{i\in S}(b_i\cdot X)
   =V_1\bigl(\conv\{G^{1/2}b_i:i\in S\}\bigr).
\end{equation}
\end{prop}
\begin{proof}
Project \(X\) onto this span and let \(Z=\sqrt{\pi/2}\,G^{1/2}g\), where \(g\) is a standard Gaussian vector in the span. By construction, \(\E|b\cdot X|=\E|b\cdot Z|\) for every \(b\). The characterization of zonoid equivalence due to Molchanov, Schmutz and Stucki~\cite[Theorem 2]{zonoid} implies that \(X\) and \(Z\) give the same expectation for every integrable even function that is positively homogeneous of degree one. The function \(x\mapsto\ran_{i\in S}(b_i\cdot x)\) has these properties. Its expectation at \(Z\) is the right-hand side of~\eqref{eq:zonoid} by~\eqref{eq:width}.
\end{proof}

As in Theorem~\ref{th:rigidity}, the hypothesis involves settings beyond the four original sites. Here it applies to all linear combinations of the timing signals. The preparation protocol supplies the range formula independently of any spectral representation.

\subsection{Contact times determined by independent spins}
A concrete realization of the timing signals uses \(r\) independent banks of \(n\) spins each. The spins \(\xi_{\alpha j}\) take the values \(\pm1\) independently with equal probabilities. Laboratory \(i\) couples to bank \(\alpha\) with integer coefficient \(b_{i\alpha}\) and makes contact when a counter reaches
\begin{equation}\label{eq:spins}
 k_i=k_0+b_i\cdot B,\qquad B_\alpha=\sum_{j=1}^n\xi_{\alpha j}.
\end{equation}
The spins can be realized as conserved Pauli \(Z\) components prepared in a product of \(|+\rangle\) states. For controls diagonal in this basis, averaging the storage cost over spin configurations gives the same result as averaging over classical random signs. Appendix~\ref{app:clock} describes a time-independent Hamiltonian that implements the sequence of operations.

Choosing the unit of time so that one bank has unit mean absolute displacement in the limit gives the binary preparation cost
\begin{equation}\label{eq:clt}
 P_n(S)=\sqrt{\frac{\pi}{2n}}\,\E\ran_{i\in S} k_i
 \ \longrightarrow\ V_1\bigl(\conv\{b_i:i\in S\}\bigr).
\end{equation}
For fixed \(r\) the central limit theorem gives \(B/\sqrt n\Rightarrow g\). The rescaled range is continuous in \(B/\sqrt n\) and bounded in magnitude by a constant times \(|B|/\sqrt n\). Since \(\E|B|^2/n=r\), uniform integrability gives convergence of the expectations. Equation~\eqref{eq:width} identifies the limit, with pair distances \(|b_i-b_j|\). This argument does not require the finite-\(n\) costs to extend to a spectral point.

\subsection{The Euler characteristic of the level surfaces}\label{sec:sections}
Between successive contact times the memory is needed for a request on a simplex precisely when some of its vertices have already made contact and others are still waiting. To describe the surface separating these two groups at time \(s\), extend the vertex times \(t_v\) to a continuous function \(\tau\) on \(K\) by affine interpolation on each tetrahedron and put \(\Sigma_s=\tau^{-1}(s)\).

\begin{prop}[Alternating sum of storage costs]\label{prop:sections}
Let \(K\) be a finite triangulation of a closed three-manifold. Suppose all requests use the same joint distribution of contact times and all mean pair costs are finite. For a shared bit put \(P(S)=\E C_S(2\mid t)\). Then
\begin{equation}\label{eq:sections}
 \boxed{\displaystyle \cA_K(P)=\E\int_{\R}\chi(\Sigma_s)\,\dd s .}
\end{equation}
\end{prop}
\begin{proof}
Fix the schedule and take \(s\) different from all vertex times. An edge with endpoints on opposite sides of \(s\) contributes one point to the section. Each triangle cut by the level contributes one segment, and a tetrahedron contributes a triangle if the level separates one vertex from the other three or a quadrilateral if it separates two pairs. These intersections form a cell decomposition of \(\Sigma_s\) since the affine interpolations agree on shared faces. If \(N_j(s)\) counts the \(j\)-simplices cut by this level, then
\[
 \chi(\Sigma_s)=N_1(s)-N_2(s)+N_3(s).
\]
For each simplex \(\sigma\), the levels cutting it fill the interval between its earliest and latest contacts, up to the finitely many vertex values. By~\eqref{eq:range} the length of this interval is \(C_\sigma(2\mid t)\). Integration therefore gives the alternating sum for the fixed schedule. The integral of \(|\chi(\Sigma_s)|\) is bounded by the sum of the ranges over all simplices. Each range is at most the sum of the pairwise intervals on that simplex, so the bound has finite expectation. Taking expectations proves~\eqref{eq:sections}.
\end{proof}

For a linear height on a complex embedded in Euclidean space the level surfaces are parallel hyperplane sections, as in the Crofton formula for intrinsic volumes~\cite[Section 3.4.3]{crofton}. In~\eqref{eq:sections} the contact times themselves determine the sections, without requiring an ambient embedding or a choice of directions.

In the star schedule of Proposition~\ref{prop:schedules}, every level strictly between \(0\) and \(N^2/2\) cuts out a copy of the link of the delayed vertex. This link is a two-sphere, so the integral equals \(2(N^2/2)=N^2\) for every choice of that vertex. More generally, the Euler characteristic of a section can be negative even though each interval of storage has nonnegative length.

\section{Curvature at finite resolution}\label{sec:resolution}
\subsection{The complete pair data on five sites}\label{sec:five}
Across a body diagonal the schedules of Proposition~\ref{prop:schedules} can be distinguished by a single Bell pair measurement. To test what can be inferred when every pair is measured, consider the boundary \(K\) of a four-simplex. Its five sites form ten edges, ten triangles and five tetrahedra. Each site reads an independent bank in~\eqref{eq:spins}. In both experiments one slot lasts \(1/3\) of a time unit and the counter runs from zero to eight. The two choices of coupling are
\[
 k_i=4+3\xi_{i1}\quad(n=1),\qquad
 k_i=4+2(\xi_{i1}+\xi_{i2})\quad(n=2).
\]
The couplings are chosen to give the same Bell pair cost and are kept fixed for all requests.

\begin{prop}[Identical costs on every pair and triple]\label{prop:five}
With one or two spins per bank all ten pairs cost one unit each and all ten triples cost \(3/2\) units each. The costs \(r_n\) on any four sites and the corresponding alternating sums are
\begin{equation}\label{eq:five}
 \begin{aligned}
 r_1&=7/4,   &\qquad \cA_K&=15/4 &&(n=1),\\
 r_2&=29/16, &\qquad \cA_K&=65/16 &&(n=2).
 \end{aligned}
\end{equation}
\end{prop}
\begin{proof}
Let \(F\) be the probability that a single contact lies to the left of a gap between consecutive possible times. The interval spanned by \(m\) independent contacts covers the gap with probability \(1-F^m-(1-F)^m\). Summing the lengths of the gaps with these weights gives the mean duration.

For one spin the slots are \(1,7\). For two spins the slots are \(0,4,8\), with probabilities \(1/4,1/2,1/4\). After multiplication by the time per slot, the respective mean durations are
\[
 2(1-2^{1-m}),\qquad
 \frac83\bigl(1-(1/4)^m-(3/4)^m\bigr).
\]
Substitution of \(m=2,3,4\) gives the stated costs and counting simplices gives \(\cA_K=5r_n-10(3/2)+10=5(r_n-1)\).
\end{proof}

On this complex the alternating sum can also be obtained from a single request on the full vertex set \(U\). Extend the contact times affinely to the solid four-simplex. At every intermediate level away from the vertex times, its section is a convex three-dimensional polytope with boundary \(\Sigma_s\) homeomorphic to a two-sphere. Equation~\eqref{eq:sections} therefore gives \(\cA_K(P)=2P(U)\). Setting \(m=5\) in the two mean durations above recovers both values in~\eqref{eq:five}.

The common pair distances determine five regular tetrahedra with three meeting at each edge. Both experiments therefore give
\begin{equation}\label{eq:sphere}
 \frac{\cR_K}{2\pi}=10-\frac{15}{\pi}\arccos(1/3)=4.122602\ldots .
\end{equation}
The difference of \(5/16\) between the two sums in~\eqref{eq:five} cannot be attributed to an unmeasured pair. It arises even with independent, identically distributed contacts at the five sites. For banks of arbitrary size, let \(r_n\) denote the four-party cost divided by the pair cost. This ratio tends to~\eqref{eq:intro} by~\eqref{eq:clt}, and \(5(r_n-1)\) tends to~\eqref{eq:sphere}. These finite experiments impose neither a spectral extension to an infinite lattice nor the condition on all linear combinations in Proposition~\ref{prop:timing}.

\subsection{Refining the periodic grid}
On a fixed triangulation, convergence of the individual costs suffices for convergence of their sum. Under refinement the number of terms grows, and the rate in~\eqref{eq:clt} becomes relevant. To study the two limits together, assign an independent bank to each even vertex of the periodic grid in Section~\ref{sec:torus}. Each even vertex \(v\) reads its own bank and each odd vertex \(o\) reads the banks of its six nearest neighbours, with contact times given by
\begin{equation}\label{eq:incidence}
 k_v-k_0=3B_v\quad(v\text{ even}),\qquad
 k_o-k_0=\sum_{v\sim o}B_v\quad(o\text{ odd}).
\end{equation}
All requests use the same timing signals. On an axial edge the response vectors differ by two in one component and by one in five others, so their squared distance is nine. On a face diagonal the two nonzero components of the difference have magnitude three, giving a squared distance of eighteen. Multiplying~\eqref{eq:clt} by \(a/3\) therefore gives limiting edge lengths \(a\) and \(\sqrt2a\). The relative coupling in~\eqref{eq:incidence} fixes the shapes of the tetrahedra without reference to their four-party costs.

Only four banks enter a central tetrahedron and six a corner tetrahedron, independently of \(N\).

\begin{thm}[Error under refinement of the periodic grid]\label{th:rate}
Let \(P_n\) be the costs for the contact times~\eqref{eq:incidence} with the calibration \(a/3\) in~\eqref{eq:clt}, and let \(l^{(n)}\) be the corresponding edge lengths on \(K_N\). For all sufficiently large \(n\) the tetrahedra are nondegenerate and there is a constant \(C\), independent of \(n\) and \(N\), such that
\begin{equation}\label{eq:rate}
 \left|\cA_{K_N}(P_n)-\frac{\cR_{K_N}(l^{(n)})}{2\pi}\right|
       +|\cA_{K_N}(P_n)|\le C\,\frac{N^2}{n}.
\end{equation}
In particular \(n/N^2\to\infty\) suffices for both measurements to converge to zero.
\end{thm}
\begin{proof}
For a bounded number of banks with bounded couplings, Appendix~\ref{app:rate} gives an error of order \(1/n\) in~\eqref{eq:clt}. After calibration the error in each cost is \(O(a/n)\). Rescaling by \(1/a\) gives two limiting tetrahedra, both nondegenerate. By~\eqref{eq:tet} the mean width is smooth in the six edge lengths in a neighbourhood of either shape. The width calculated from the measured lengths therefore differs from its limiting value by \(O(a/n)\) in the original units.

The face terms in~\eqref{eq:balance} vanish identically. Summing the tetrahedral errors over \(5N^3\) cells gives \(O(N^3a/n)=O(N^2/n)\) for the first term of~\eqref{eq:rate}. For the second, compare each term of~\eqref{eq:alt} with its value on the flat grid, where the sum vanishes.
\end{proof}

\begin{figure}[htb]
\centering
\includegraphics[width=\linewidth]{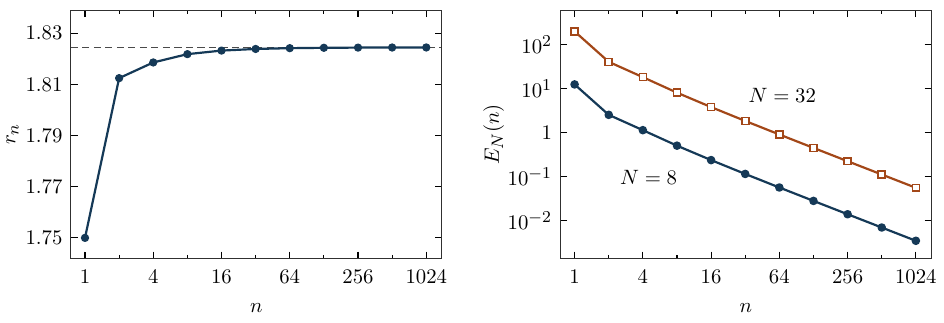}
\caption{The ratio \(r_n\) of the four-party cost to the pair cost on a regular tetrahedron (left) and the error \(E_N(n)=|\cA_{K_N}(P_n)-\cR_{K_N}(l^{(n)})/(2\pi)|\) on two periodic grids of unit side (right). The points are calculated from the binomial probabilities for \(n\) spins per bank in~\eqref{eq:spins}. The dashed line marks the limiting ratio~\eqref{eq:intro}.}
\label{fig:convergence}
\end{figure}

For the calculation in Figure~\ref{fig:convergence}, let \(b_n,d_n\) denote the costs on an axial edge and a face diagonal, and \(C_n,H_n\) the costs on a central and a corner tetrahedron, respectively, all in units of \(a\). Counting shared simplices only once gives, per cube, three axial edges, three face diagonals, six triangles on the square faces and four internal equilateral triangles. Equation~\eqref{eq:alt} reduces to
\begin{equation}\label{eq:counts}
 \frac{\cA_{K_N}(P_n)}{N^2}=C_n+4H_n-3b_n-6d_n .
\end{equation}
Replacing \(C_n,H_n\) by the widths calculated from \(b_n,d_n\) gives the Regge functional in the same units. Write
\[
 A_{N,n}=\cA_{K_N}(P_n),\qquad
 G_{N,n}=\frac{\cR_{K_N}(l^{(n)})}{2\pi}.
\]
To find the leading error it suffices to calculate the change of the widths to first order in the measured edge lengths.

\begin{thm}[Resolution required on the periodic grid]\label{th:sharp}
For the independent spins and equally spaced time slots of~\eqref{eq:incidence}, with the calibration of Theorem~\ref{th:rate}, let \(\kappa=19/(108\pi)\). Uniformly in even \(N\ge4\), as \(n\to\infty\),
\begin{equation}\label{eq:sharp}
 \frac{A_{N,n}-G_{N,n}}{N^2}=-\frac{\kappa}{n}+o(n^{-1}),
 \qquad \frac{G_{N,n}}{N^2}=O(n^{-2}).
\end{equation}
Along any sequence with \(N,n\to\infty\), the unscaled difference \(A_{N,n}-G_{N,n}\) tends to zero if and only if \(n/N^2\to\infty\). If \(n/N^2\to\lambda\in(0,\infty)\), then \(G_{N,n}\to0\) and \(A_{N,n}\to-\kappa/\lambda\).
\end{thm}
\begin{proof}
In units of \(a\), the two edge lengths differ from \(1,\sqrt2\) by \(O(1/n)\) by Appendix~\ref{app:rate}. The function \(G_{N,n}/N^2\) of these lengths is independent of \(N\) by the cell counts in~\eqref{eq:counts}. It is smooth near the flat shapes and vanishes there. By the Euclidean Schl\"afli identity~\cite{schlafli}, \(\sum_{e\subset T}l_e\,\dd\theta_{eT}=0\) on each tetrahedron, so \(\dd\cR_K=\sum_e\eps_e\,\dd l_e\). The deficits vanish at the flat shapes, giving the second estimate by Taylor expansion.

To calculate the first variation of a cell width, the same identity applied to~\eqref{eq:tet} gives
\[
 \dd V_1(T)=\sum_{e\subset T}p_{eT}\,\dd l_e,\qquad
 p_{eT}=\frac{\pi-\theta_{eT}}{2\pi}.
\]
Take \(p_{eT}\) at the flat shapes. Then \(V_1(T)\) for the measured lengths equals \(\sum_{e\subset T}p_{eT}l_e^{(n)}+O(a/n^2)\). Appendix~\ref{app:sharp} evaluates the difference between the cost and this linear expression in units of \(a\). The coefficients of \(-1/n\) are \(1/(12\pi)\) for a central cell and \(5/(216\pi)\) for a corner cell. The face errors in~\eqref{eq:balance} vanish. Each cube contributes one central and four corner cells, giving \(\kappa\) in~\eqref{eq:sharp} since \(N^3a=N^2\). The two local distributions are independent of \(N\), which makes the remainder uniform.

Finally, \(A_{N,n}-G_{N,n}=-(\kappa+o(1))N^2/n\) with \(\kappa>0\). This proves the equivalence and both limits.
\end{proof}

\begin{table}[htb]
\centering
\caption{The periodic grid with \(n=N^2\) spins per bank. Both sums use the measured lengths. The last column compares the absolute error with \(\kappa=0.05599896\ldots\).}
\label{tab:critical}
\vspace{6pt}
\begin{tabular}{rrrrr}
\toprule
\(N\)&\(n\)&\(A_{N,n}\)&\(G_{N,n}\)&\(\lvert A_{N,n}-G_{N,n}\rvert-\kappa\)\\
\midrule
4 & 16   & \(-0.05821642\) & \(0.00141556\) & \(0.00363302\)\\
8 & 64   & \(-0.05653328\) & \(0.00035717\) & \(0.00089149\)\\
16& 256  & \(-0.05613131\) & \(0.00008950\) & \(0.00022184\)\\
32& 1024 & \(-0.05603197\) & \(0.00002239\) & \(0.00005540\)\\
\bottomrule
\end{tabular}
\end{table}

At \(n=N^2\) the error in the cost of an individual tetrahedron relative to its width is of order \(N^{-3}\). There are \(5N^3\) tetrahedra, and the two types contribute with the same sign. Table~\ref{tab:critical} shows the resulting finite difference as the grid is refined. By~\eqref{eq:sections} the sign of the sum depends on the topology of the level surfaces of the contact times.

\newpage
To see how a negative sum arises, take one realization of~\eqref{eq:incidence} with \(n=1\) and \(B_v=(-1)^{v_3}\), where \(v_3\) is the third integer coordinate. In slots relative to \(k_0\), the even vertices have times \(\pm3\) and the odd vertices \(\pm2\), with the sign alternating between successive horizontal layers. For \(|s|<2\) the section cuts the same simplices as a horizontal plane through each layer of cubes. It is a union of tori, each of Euler characteristic zero.

For \(2<s<3\) only the \(N^3/4\) vertices at time \(3\) lie above the section. There are two of them in each cube, so all five tetrahedra are cut. The section crosses six axial edges at each of these vertices and, counting shared simplices once, two diagonals on vertical faces per cube. It meets four internal triangles and four triangles on vertical faces per cube. Only alternate horizontal layers contribute, giving one further triangle per cube on average. The same counts hold for \(-3<s<-2\) by symmetry. Hence
\[
 \frac{\chi(\Sigma_s)}{N^3}=\left(2+\frac64\right)-(4+4+1)+5=-\frac12 .
\]
The two outer intervals each last one slot. The integral in~\eqref{eq:sections} for this realization is therefore \(-N^3\) in slot units, or \(-\sqrt{\pi/2}\,N^2/3\) after calibration. For the sequence \(n=N^2\), Theorem~\ref{th:sharp} shows that the expected integral tends to \(-19/(108\pi)\) as \(N\to\infty\), while the Regge functional tends to zero.

\section{Discussion}\label{sec:discussion}
A direct Bell pair measurement need not give the intrinsic distance between two sites on the triangulation. When \(N\) is divisible by four, for instance, two even sites half a period apart on a coordinate axis have intrinsic distance \(1/2\). In the star their pair cost is \(\sqrt2/N\), which tends to zero under refinement.

On the five sites of Proposition~\ref{prop:five} every pair has been measured. The two experiments still disagree on the mean time for which a label has to be kept when four sites request it together. An extension to an infinite lattice as in Theorem~\ref{th:rigidity}, or access to all linear combinations of the signals as in Proposition~\ref{prop:timing}, supplies information beyond these ten measurements. Under either set of hypotheses the mean width calculated from six distances predicts the corresponding four-party cost.

\section{Conclusion}
For a quantum memory the alternating sum of storage costs is the expected integral of the Euler characteristic of the level surfaces. When the mean-width relation holds on each simplex, the same sum gives the Regge functional divided by \(2\pi\). For the periodic spin protocol, convergence on each fixed cell leaves a finite error in the sum if \(n/N^2\) is held fixed. With equally spaced slots the error vanishes precisely when \(n/N^2\to\infty\) in the joint limit. For the physical clock in Appendix~\ref{app:clock} the correction to the cost can be of order \(1/n\) per rescaled cell. The upper bound of Theorem~\ref{th:rate} still applies, but the leading coefficient for that clock remains to be determined. A curved continuum limit would also require compatible couplings on neighbouring cells and convergence of the Regge curvature measures.

\clearpage
\section*{Declarations}
\noindent\textbf{Funding.} This research received no external funding.\par
\noindent\textbf{Competing interests.} The author declares no competing interests.\par
\noindent\textbf{Data availability.} The ancillary files include the numerical tables and the Python scripts used to generate the periodic triangulations, enumerate the five-site schedules, construct the level surfaces, evaluate the binomial sums and the coefficients in Appendix~\ref{app:sharp}, check the clock evolution and produce both figures.\par
\noindent\textbf{Use of artificial intelligence.} The author used OpenAI's ChatGPT and Codex to construct the examples, formulate and prove the mathematical results, and draft and revise the manuscript. This work included the arguments on spectral extensions, the memory model and the asymptotic expansion under refinement. The same tools assisted with the code for the figures and numerical checks.

\clearpage
\appendix
\section{Rate of convergence for independent spins}\label{app:rate}
To control the sum of the errors over a growing number of tetrahedra, Theorem~\ref{th:rate} requires a bound uniform in the contributions of the other spin banks.

\begin{lem}\label{lem:stein}
Let \(W=n^{-1/2}\sum_{j=1}^n\xi_j\), where the \(\xi_j\) are independent fair signs, and let \(g\) be standard normal. There is an absolute constant \(C\) such that
\[
 \sup_{b\in\R}\left|\E(W-b)_+-\E(g-b)_+\right|\le C/n ,
 \qquad x_+=\max(x,0).
\]
\end{lem}
\begin{proof}
For \(h(x)=(x-b)_+\), the normal Stein equation and its bounded solution are~\cite{stein}
\[
 f'(x)-xf(x)=h(x)-\E h(g),\qquad
 f(x)=e^{x^2/2}\int_{-\infty}^x\bigl(h(t)-\E h(g)\bigr)e^{-t^2/2}\,\dd t .
\]
The bound \(|h(t)-\E h(g)|\le |t|+\E|g|\) is uniform in \(b\). For \(x>0\), the integral defining \(f\) can be written as the negative of the integral from \(x\) to infinity. Estimating the nearer tail on each half-line gives a uniform bound on \(f\). The equation then implies \(|f'(x)|\le C(1+|x|)\) and, away from \(b\),
\[
 f''=f+xf'+\mathbf1_{\{x>b\}},\qquad f'''=2f'+xf'' .
\]
It follows that \(|f'''(x)|\le C(1+|x|^3)\) away from \(b\). At \(b\) the first derivative is continuous and the second derivative has a jump of one.

Let \(\delta=n^{-1/2}\) and \(U=W-\delta\xi_1\). Independence and exchangeability give
\[
 \E f'(W)=\E\frac{f'(U+\delta)+f'(U-\delta)}2,\qquad
 \E Wf(W)=\E\frac{f(U+\delta)-f(U-\delta)}{2\delta}.
\]
By the Stein equation the difference of these expectations is \(\E h(W)-\E h(g)\). It is also the expected error of the trapezoid rule for the average of \(f'\) over \([U-\delta,U+\delta]\). Subtracting \(h\) from \(f'\) removes the jump in the derivative. For \(f'-h\) the bound on \(f'''\) gives an error of at most \(C\delta^2(1+|U|^3)\), whose expectation is \(O(\delta^2)\) since \(\E U^4\le3\). For \(h\) the error is at most \(2\delta\) and vanishes unless \(|U-b|\le\delta\). The interval contains at most two atoms of \(U\), each of probability \(O(n^{-1/2})\) by the central binomial coefficient bound. Both contributions are therefore \(O(1/n)\).
\end{proof}

Now replace the standardized spin sums by independent normal variables one at a time, conditioning on the remaining banks. As a function of the variable \(x\) being replaced, the range is a sum of two maxima of affine functions. It is convex and piecewise linear, with slopes bounded in absolute value by twice the largest absolute coupling. It can therefore be written as an affine function plus a nonnegative linear combination of functions \((x-b)_+\). The coefficients sum to the total increase in slope, at most four times the largest absolute coupling. The affine part has the same expectation under both laws. Lemma~\ref{lem:stein} bounds the change in the remaining terms by \(O(1/n)\), uniformly in the other banks. The same order holds for the sum over a bounded number of banks.

\subsection*{Dependence on the shape of the cells}
Consider a family of closed meshes with \(O(h^{-3})\) tetrahedra of diameter comparable to \(h\). Suppose each cell uses a bounded number of banks and that the response vectors divided by \(h\) are uniformly bounded. Assume also that the limiting tetrahedra rescaled by \(1/h\) lie in a compact family of nondegenerate shapes and that the costs agree on common faces for every \(n\). The contact times in Proposition~\ref{prop:memory} allow real coefficients here.

The error per cell is then \(O(h/n)\). As in Theorem~\ref{th:rate}, summing over the mesh gives an absolute error of \(O(1/(nh^2))\) in the approximation of \(\cR_K/(2\pi)\) for the limiting lengths. Convergence to a smooth metric is a separate issue.
\clearpage
\section{Leading error for equally spaced contacts}\label{app:sharp}
In units of the grid spacing \(a\), the four response vectors \(z_i\) in~\eqref{eq:incidence} for the two types of tetrahedra are
\[
 \begin{array}{lll}
 C\text{ (central)}& e_1,e_2,e_3,e_4 &\text{in }\R^4,\\
 H\text{ (corner)}& e_1,e_2,e_3,(1,1,1,1,1,1)/3 &\text{in }\R^6 .
 \end{array}
\]
Here \(e_j\) are the coordinate vectors in the space of the banks. Write \(r\) for its dimension, \(W_n=B/\sqrt n\), \(g\) for a standard Gaussian vector in \(\R^r\), and \(\alpha=\sqrt{\pi/2}\). For the edge \(e=ik\) put \(d_e=z_i-z_k\), \(\ell_e=|d_e|\), \(\theta_e=\theta_{eT}\) and \(p_e=(\pi-\theta_e)/(2\pi)\), all at the limiting shape \(T\). Define
\begin{equation}\label{eq:F}
 F_T(x)=\ran_i(z_i\cdot x)-\sum_{e\subset T}p_e|d_e\cdot x| .
\end{equation}
By~\eqref{eq:width} and~\eqref{eq:tet}, \(\E F_T(g)=0\). The difference required in the proof of Theorem~\ref{th:sharp} is exactly
\[
 \alpha\E F_T(W_n)=\frac{1}{a}\left(P_n(T)-\sum_{e\subset T}p_e l_e^{(n)}\right).
\]
The subtraction in~\eqref{eq:F} also accounts for the possibility that two contacts fall in the same slot. Such ties can affect a first order calculation even though their probability tends to zero.

\subsection*{The changes of slope at equal contact times}
Write \(F=F_T\) and let \(\phi_r\) denote the standard normal density. On the hyperplane \(L_e=d_e^\perp\) the projections of the endpoints \(i,k\) agree. Define \(I_e\) there to be one if their common value is the maximum or the minimum of the four projections, and zero otherwise. Away from intersections with the other planes, the jump of the normal derivative of \(F\), taken in the direction \(d_e/\ell_e\), is
\begin{equation}\label{eq:jump}
 J_e=\ell_e(I_e-2p_e).
\end{equation}
Indeed, exchanging the two endpoints changes the slope of the range by \(\ell_e\) only at an extremum, while the absolute value in the edge term changes slope by \(2\ell_e\).

Project the two vectors from \(z_i\) to the remaining vertices onto \(L_e\) and normalize them to obtain \(u,v\). Their angle is the interior dihedral angle \(\theta_e\). On \(L_e\), the two other projections lie on the same side of the tied value precisely when \((u\cdot x)(v\cdot x)>0\), apart from further ties. For a standard Gaussian \(g_e\) on \(L_e\) this event has probability \(1-\theta_e/\pi=2p_e\), by uniformity of the angle in the plane of \(u,v\). Hence, on each plane separately,
\begin{equation}\label{eq:cancel}
 \int_{L_e}\phi_r(y)J_e(y)\,\dd S(y)
   =\frac{\E J_e(g_e)}{\sqrt{2\pi}}=0 .
\end{equation}

\subsection*{The binomial lattice}
Let \(h=2/\sqrt n\) and let the components of \(\delta\) be zero for even \(n\) and \(1/2\) for odd \(n\). The support of \(W_n\) lies in \(\Lambda_h=h(\Z^r+\delta)\). With \(H_4(s)=s^4-6s^2+3\), the expansion to be proved is
\begin{equation}\label{eq:hermite}
 \E F(W_n)=-\frac{1}{12n}\sum_{j=1}^r\E[H_4(g_j)F(g)]+o(n^{-1}).
\end{equation}
For a single coordinate \(s\) of the lattice, Stirling's formula applied to the binomial mass gives
\[
 2^{-n}\binom{n}{(n+s\sqrt n)/2}
 =h\phi_1(s)\left(1-\frac{H_4(s)}{12n}
          +O\left(\frac{1+|s|^8}{n^2}\right)\right).
\]
This estimate is uniform for \(|s|\le\sqrt{32\log n}\). In the logarithm of the ratio to \(h\phi_1(s)\), the terms of order \(1/n\) from the exponential, the prefactor and the factorial correction are respectively \(-s^4/12\), \(s^2/2\) and \(-1/4\), divided by \(n\). The next terms are \(O((1+|s|^6)/n^2)\) before exponentiation. Outside this interval the tails contribute \(o(n^{-1})\) even with the linear growth of \(F\), by \(\E\exp(tW_{n,j})\le\exp(t^2/2)\) and the Gaussian tail bound.

In the product of the \(r\) expansions, the term already multiplied by \(1/n\) needs only ordinary Riemann convergence. For the leading term it remains to show that, for either shift,
\begin{equation}\label{eq:midpoint}
 h^r\sum_{x\in\Lambda_h} f(x)-\int_{\R^r}f(x)\,\dd x=o(h^2),
 \qquad f=\phi_r F .
\end{equation}
Partition space into cubes of side \(h\) centred at the lattice points. In the estimates below a polynomial in the distance from the origin times \(\exp(-|x|^2/4)\) bounds the derivatives up to order three on each smooth piece, including one-sided limits. These bounds are summable with the respective volume factors, also on the planes.

On cubes disjoint from the planes, Taylor expansion gives a total midpoint error of
\[
 -\frac{h^2}{24}\int_{\R^r\setminus\bigcup_e L_e}\Delta f(x)\,\dd x+o(h^2).
\]
Here \(\Delta f=(|x|^2-r-2)\phi_r F\) off the planes, since \(F\) is linear on each region. The integral vanishes by radial integration and \(\E F(g)=0\). Cubes within a fixed multiple of \(h\) of an intersection of two distinct planes have total Gaussian weighted volume \(O(h^2)\), since each such intersection has codimension two. The variation of \(f\) in a cube is \(O(h)\) times the stated bound, so these cubes contribute \(O(h^3)\).

For the other cubes meeting \(L_e\), put \(\eta=d_e/\ell_e\) and write the centre as \(y+ht\eta\) with \(y\in L_e\). The excluded neighbourhoods of the intersections can be chosen wide enough that no other plane intervenes between the cube and \(y\). Up to an affine function, the first order expansion at \(y\) is \(\phi_r(y)J_e(y)(\eta\cdot x)_+\). Thus the midpoint error in this cube is
\[
 h^{r+1}c_\eta(t)\phi_r(y)J_e(y),\qquad
 c_\eta(t)=t_+-\int_{[-1/2,1/2]^r}(t+\eta\cdot w)_+\,\dd w ,
\]
up to remainders of order \(h^{r+2}\) times the same bound. Their sum over these cubes is \(O(h^3)\).

Since \(d_e\) has rational coordinates, write \(\eta=m/|m|\) with \(m\) a primitive integer vector. For a cube centred at \(h(z+\delta)\), \(z\in\Z^r\), to meet \(L_e\), its centre must satisfy
\[
 t=\frac{k+m\cdot\delta}{|m|},\qquad k=m\cdot z,\qquad
 |k+m\cdot\delta|\le\frac12\sum_{j=1}^r|m_j|.
\]
Only finitely many layers can therefore contribute for either parity of \(n\). For instance, on an axial edge choose the orientation and the order of the banks so that \(m=(2,-1,-1,-1,-1,-1)\). For odd \(n\) one has \(m\cdot\delta=-3/2\), so no centre lies on the plane, although cubes on either side still meet it.

For each fixed \(t\), before the intersections are excluded, the projected centres form a translate of \(h(\Z^r\cap L_e)\). This lattice has covolume \(h^{r-1}|m|\), since successive layers are spaced by \(h/|m|\) and the full lattice has covolume \(h^r\). Tile \(L_e\) by fundamental cells of diameter \(O(h)\) centred at the projected points. The cells omitted near the intersections, together with those meeting a discontinuity of \(J_e\), lie in strips of width \(O(h)\) about the subspaces \(L_e\cap L_{e'}\), \(e'\ne e\). Each subspace has codimension one in \(L_e\), so the integral and the Riemann sum over these strips are both \(O(h)\) by the Gaussian bound. On each remaining cell \(J_e\) is constant and the gradient of \(\phi_r\) has an integrable Gaussian bound. Thus
\[
 h^{r-1}\sum_{y\ {\rm in\ the\ layer}}\phi_r(y)J_e(y)
 \ \longrightarrow\ \frac{1}{|m|}\int_{L_e}\phi_r J_e\,\dd S=0
\]
by~\eqref{eq:cancel}. Since \(c_\eta(t)\) is constant throughout a layer, the leading terms in the cube errors sum to \(h^2c_\eta(t)\) times the expression on the left. Each layer therefore contributes \(o(h^2)\), proving~\eqref{eq:midpoint} and hence~\eqref{eq:hermite} for both parities.

\subsection*{Evaluation of the coefficient}
Since \(H_4(x_j)\phi_r=\partial_j^2((x_j^2-1)\phi_r)\), integration by parts twice reduces the expectation in~\eqref{eq:hermite} to the changes of slope. In the sense of distributions, \(\partial_j^2 F\) is the sum of surface measures on \(L_e\) with densities \(d_{e,j}^2J_e/\ell_e^2\). This follows by integrating the constant first derivatives on the regions bounded by the planes. Continuity removes the boundary term at the first integration. It follows that
\[
 \E[H_4(g_j)F(g)]=
 \sum_e\frac{d_{e,j}^2}{\sqrt{2\pi}\,\ell_e}
 \E\bigl[(g_{e,j}^2-1)(I_e(g_e)-2p_e)\bigr].
\]
In the plane of \(u,v\) take orthonormal axes \(b_\pm=(u\pm v)/|u\pm v|\). The event \(I_e=1\) consists of two opposite sectors centred on the \(b_+\) axis with half-angle \(\beta=(\pi-\theta_e)/2\). Components orthogonal to this plane drop out by independence and centring. The squared radial coordinate has mean two, and for the angle \(\psi\) from \(b_+\) one has
\[
 \E[I_e\cos(2\psi)]=\frac1\pi\int_{-\beta}^{\beta}\cos(2\psi)\,\dd\psi
 =\frac{\sin\theta_e}{\pi},\qquad \E[I_e\sin(2\psi)]=0.
\]
Expanding the square of the \(j\)th coordinate therefore gives
\[
 \E[(g_{e,j}^2-1)(I_e-2p_e)]
 =\frac{\sin\theta_e}{\pi}(b_{+,j}^2-b_{-,j}^2).
\]
Using \(\alpha/\sqrt{2\pi}=1/2\) in~\eqref{eq:hermite} yields
\begin{equation}\label{eq:coefficient}
 \alpha\E F_T(W_n)=-\frac{\kappa_T}{n}+o(n^{-1}),\qquad
 \kappa_T=\frac{1}{24\pi}\sum_{e\subset T}\frac{\sin\theta_e}{\ell_e}Q_e,\quad
 Q_e=\sum_jd_{e,j}^2(b_{+,j}^2-b_{-,j}^2).
\end{equation}

The three edge types give the following values by projection of the response vectors above.
\begin{center}
\begin{tabular}{lccccc}
\toprule
Edge & Multiplicity & \(\ell_e\) & \(\sin\theta_e\) & \(Q_e\) & \(Q_e\sin\theta_e/\ell_e\)\\
\midrule
Central & 6 & \(\sqrt2\) & \(2\sqrt2/3\) & \(1/2\) & \(1/3\)\\
Corner, base & 3 & \(\sqrt2\) & \(\sqrt{2/3}\) & \(1/(3\sqrt3)\) & \(1/9\)\\
Corner, axial & 3 & \(1\) & \(1\) & \(2/27\) & \(2/27\)\\
\bottomrule
\end{tabular}
\end{center}
For example, on an axial edge from \(z_4\) to \(e_1\) in the corner cell the vectors \(u=e_2-z_4\) and \(v=e_3-z_4\) are already orthonormal. Thus \(b_{+,j}^2-b_{-,j}^2=2u_jv_j\). All squared components of \(d_e\) equal \(1/9\) except the first, which equals \(4/9\). Orthogonality leaves \(Q_e=2(4/9-1/9)u_1v_1=2/27\). Summation in~\eqref{eq:coefficient} gives
\[
 \kappa_C=\frac1{12\pi},\qquad
 \kappa_H=\frac5{216\pi},\qquad
 \kappa_C+4\kappa_H=\frac{19}{108\pi}.
\]
\clearpage
\section{Physical time in the memory protocol}\label{app:clock}
Equation~\eqref{eq:spins} specifies the order in which the laboratories interact with the memory. A time-independent Hamiltonian can implement this sequence, but the physical time spent at each counter value need not be the same. The following calculation relates the integrated memory cost to the number of slots in Section~\ref{sec:memory}.

For the integer couplings of~\eqref{eq:spins}, choose a positive integer \(A\ge\max_i\sum_\alpha|b_{i\alpha}|\) and set \(L=4An\), \(k_0=L/2\). All contacts then lie in the central half of the clock. At step \(k\) the unitary \(U_k\) implements the gates of Proposition~\ref{prop:memory} on the memory and the outputs scheduled for that step. The spin values and the register specifying the requested subset serve as conserved controls. On unused slots \(U_k=I\). In units with \(\hbar=1\), a history clock~\cite{clock} with perfect transfer couplings~\cite{transfer} has Hamiltonian
\begin{equation}\label{eq:ham}
 H=\sum_{k=1}^{L}\frac{\sqrt{k(L-k+1)}}{L}
  \bigl(|k\rangle\langle k-1|\otimes U_k+
        |k-1\rangle\langle k|\otimes U_k^\dagger\bigr).
\end{equation}
The block diagonal unitary with blocks \(U_k\cdots U_1\) conjugates the free clock into~\eqref{eq:ham}. The free clock is \(2J_x/L\) in the spin-\(L/2\) representation. For an initial clock position of zero, the occupation probabilities and the transfer time are
\[
 p_k(t)=\binom Lk\sin^{2k}(t/L)\cos^{2(L-k)}(t/L),\qquad
 T=\pi L/2 .
\]
At time \(T\) the clock reaches position \(L\) with the same phase in all control sectors. The memory returns to its initial state and the output registers contain the requested state in every sector.

For a binary label the memory is active from the first requested contact up to, but excluding, the last. Its cost is the time integral of the expectation of the projector onto these clock positions. The contribution of position \(k\) is
\[
 w_k=\int_0^T p_k(t)\,\dd t
 =\frac L2\frac{\Gamma(k+1/2)}{\Gamma(k+1)}
          \frac{\Gamma(L-k+1/2)}{\Gamma(L-k+1)} .
\]
Equivalently, the cost is the range of \(s(k_i)\) over the requested sites, where \(s(k)=\sum_{j<k}w_j\). The cut argument of Proposition~\ref{prop:memory} applies to the ordered product of gates. Since the Hamiltonian also permits reverse transitions, this argument supplies no general lower bound for continuous-time interactions.

On the central half of the clock, Stirling's formula gives
\[
 |w_k-1|\le C\left(L^{-1}+(k-L/2)^2/L^2\right).
\]
For a fixed simplex let \(D=\max_{i\in S}|k_i-k_0|\). The second and fourth moments of the spin sums give \(\E D=O(\sqrt n)\) and \(\E D^3=O(n^{3/2})\). Summing the bound on \(|w_k-1|\) between the first and last contacts gives an expected correction of \(O(\E D/L+\E D^3/L^2)=O(n^{-1/2})\) to the slot count. The normalization in~\eqref{eq:clt} reduces this correction to \(O(1/n)\). Theorem~\ref{th:rate} therefore holds for the physical clock with \(A=6\) as well.

A numerical check of~\eqref{eq:ham} used four independent banks with coupling three, one spin per bank and \(L=24\). Direct evolution of the clock, memory and four outputs in each of the sixteen spin configurations gave a final fidelity within \(10^{-13}\) of unity. The integrated cost agreed with the sum of the \(w_k\) to within \(10^{-12}\). The model assumes that the controls can compare the clock position with collective spin sums and that each laboratory has a single logical contact with the memory.
\clearpage
\section{Concentration of the error on a flat torus}\label{app:sparse}
Theorem~\ref{th:torus} requires a single spectral point on the entire vertex set. Suppose instead that each tetrahedron has its own spectral point and that adjacent tetrahedra agree on the prices of all shared labels supported on their common face. For any set \(\mathcal B\) of central tetrahedra, assign \(\PS\) to the cells in \(\mathcal B\) and \(\PW\) to the others. All edge and face prices remain unchanged. By~\eqref{eq:tet} and~\eqref{eq:arms}, each selected tetrahedron contributes an excess \(d_*/N\), where
\[
 d_*=\sqrt2\left(\frac{3\arccos(1/3)}{\pi}-1\right)=0.248166\ldots .
\]
The alternating sum is exactly \(d_*|\mathcal B|/N\). Selecting the central tetrahedra along a single periodic row of cubes therefore gives a nonzero error independent of the mesh size, even though the selected fraction of the \(5N^3\) tetrahedra tends to zero.

\begin{prop}\label{prop:weak}
For any finite nonnegative Borel measure \(\lambda\) on the flat torus, there is a sequence of triangulations with \(O(N)\) selected tetrahedra for which
\[
 \nu_N=\frac{d_*}{N}\sum_{T\in\mathcal B}\delta_{b_T}
 \ \rightharpoonup\ \lambda ,
\]
where \(b_T\) is the barycentre of \(T\).
\end{prop}
\begin{proof}
Take \(N=m^4\) with \(m\) even and partition the torus into \(m^3\) half-open boxes \(Q\) of side \(1/m\). In each box select \(\lfloor N\lambda(Q)/d_*\rfloor\) distinct central tetrahedra. Each box contains \(m^9\) candidates, while the number requested on the entire torus is at most \(m^4\lambda(\Tor)/d_*\). The selection is therefore possible for all sufficiently large \(m\). Within each box the mass moves by a distance of at most \(\sqrt3/m\) and the rounding error is less than \(d_*/N\). For a continuous test function \(w\) with modulus of continuity \(\omega_w\), these two bounds give
\[
 \left|\int w\,\dd\nu_N-\int w\,\dd\lambda\right|
 \le\lambda(\Tor)\,\omega_w(\sqrt3/m)+\frac{d_*}{m}\|w\|_\infty .
\]
Both terms tend to zero as \(m\to\infty\).
\end{proof}
The limiting measure describes the error in the price sum, while the Regge measure vanishes on every mesh. The construction does not establish the existence of a common spectral point for a general mixed assignment.
\end{document}